\documentclass{article}
\usepackage{spconf}
\usepackage{amsmath,amssymb}
\usepackage{graphicx}
\usepackage{booktabs}
\usepackage{cite}
\usepackage{xurl}
\usepackage{balance}
\usepackage[hidelinks]{hyperref}

\makeatletter
\def\bstctlcite{\@ifnextchar[{\@bstctlcite}{\@bstctlcite[@auxout]}}
\def\@bstctlcite[#1]#2{\@bsphack
  \@for\@citeb:=#2\do{%
    \edef\@citeb{\expandafter\@firstofone\@citeb}%
    \if@filesw\immediate\write\csname #1\endcsname{\string\citation{\@citeb}}\fi}%
  \@esphack}
\makeatother

\newif\ifincludeappendix
\includeappendixfalse

\title{THE ICASSP 2027 AUDIO EDITING CHALLENGE: AN OVERVIEW}
\name{\parbox{0.96\textwidth}{\centering
Zhikang Niu$^{1,*}$,
Wenming Tu$^{1,2,*}$,
Ziyang Ma$^{1,3}$,
Ruiyang Xu$^{1}$,
Hankun Wang$^{1}$,
Bohan Li$^{1}$,\\[2pt]
Ruiqi Yan$^{1}$,
Zilong Zheng$^{2}$,
Chunxiang Jin$^{4}$,
Pengcheng Zhu$^{4}$,
Hung-yi Lee$^{5}$,\\[2pt]
Jinyu Li$^{6}$,
Carlos Busso$^{7}$,
Kai Yu$^{1}$,
Eng Siong Chng$^{3}$,
Xie Chen$^{1, \dagger}$%
}\thanks{$^{*}$Equal contribution. $^{\dagger}$ Corresponding author.}}

\address{\parbox{0.96\textwidth}{\centering\normalsize
$^{1}$Shanghai Jiao Tong University \quad
$^{2}$Beijing Institute for General Artificial Intelligence\\
$^{3}$Nanyang Technological University \quad
$^{4}$Ant Group \quad
$^{5}$National Taiwan University\\
$^{6}$Microsoft Corporation \quad
$^{7}$Carnegie Mellon University%
}}

\begin{document}
\ninept
\bstctlcite{IEEEexample:BSTcontrol}
\maketitle

\begin{abstract}
Recent generative audio models have made it increasingly feasible to modify audio through natural-language instructions, yet reliable general-purpose audio editing across speech, music, environmental sound, and their mixtures remains an open problem. On the public MMAE benchmark, early editing systems achieve below 5\% Exact Match Rate (EMR), exposing a wide gap between generating plausible audio and faithfully executing complex instructions while preserving unedited content. To address this bottleneck, we organized the ICASSP 2027 Audio Editing Challenge across two complementary tracks: \textbf{Track~1: Single Model Track}, benchmarking intrinsic end-to-end editing capability on single-complexity tasks, and \textbf{Track~2: Agent Track}, evaluating autonomous multi-tool orchestration, planning, and iterative self-correction across all complexity levels. Evaluated on two unreleased, human-verified 500-item MMAE blind test sets, the challenge attracted 134 registered teams from 17 countries and regions, with 15 teams in Track~1 and 31 in Track~2 completing blind evaluation. Top systems substantially outperformed the official baselines, raising blind-test EMR from 7.00\% to 21.67\% in Track~1 and from 8.60\% to 31.40\% in Track~2.
\end{abstract}


\section{Introduction}
\label{sec:intro}

Editing audio as naturally as editing text requires joint perception, reasoning, and controllable generation, whether removing audience applause while leaving speaker timbre and room acoustics intact, replacing sung lyrics while preserving accompaniment, or refining a recording over multiple dependent turns. Recent research has progressed rapidly across domain-specific editors for speech, music, or sound effects (e.g., VoiceCraft~\cite{peng2024voicecraft}, MusicMagus~\cite{zhang2024musicmagus}, AUDIT~\cite{wang2023audit}, CosyEdit~\cite{cosyedit}, and dots.tts.edit~\cite{dotsttsedit}), unified generative frameworks spanning multiple modalities and operations~\cite{tao2025mmedit,tian2026audioomni,unisonate,acestep_1p5,li2026unison,mimoaudio,audiochat,auk2026}, few-step distillation for foundation editors such as Route-DMD~\cite{huo2026routedmd}, language-model-guided pipelines~\cite{lan2025smartdj}, and large-scale open instruction-editing corpora such as VoxCanvas-41M~\cite{niu2026voxcanvas}.

Despite these advances, current systems remain brittle when instructions demand precise temporal localization, multi-step reasoning, cross-modality mixtures, or multi-round interaction. Even when a target modification succeeds, models frequently alter speaker identity, musical structure, background ambience, or overall acoustic fidelity. On the Massive Multitask Audio Editing (MMAE) benchmark~\cite{ma2026mmae}, prior systems achieve an Exact Match Rate (EMR) below 5\%, highlighting the difficulty of making precise edits while preserving unrelated audio attributes.

To catalyze progress across speech, music, audio generation, signal processing, and multimodal AI, we launched the \textbf{ICASSP 2027 Audio Editing Challenge}\footnote{\url{https://audio-editing-challenge.github.io/}}. Unlike prior benchmarks restricted to isolated domains or fixed operation types, this challenge evaluates open-source general-purpose audio editors along two distinct paradigms: intrinsic single-model transformation versus agentic multi-tool orchestration. This paper summarizes the track definitions, baseline systems, evaluation protocol, and challenge results.

\section{Challenge Tracks}
\label{sec:tracks}
Each task instance provides one or more input waveforms alongside natural-language editing instructions, requiring systems to output the final edited waveform. Tasks span seven modality configurations (sound, music, speech, sound--music, sound--speech, music--speech, and sound--music--speech), covering both local operations (\emph{addition, removal, replacement, extraction, alteration}) and global operations (\emph{foreground change, background change, alteration}).

\subsection{Track 1: Single Model Track}
\label{ssec:track1}

Participants develop a \emph{single, end-to-end audio editing model} that directly maps input audio and text instructions to edited waveforms. All learned perception and generation components must reside within one unified model without delegating to external ASR, source separation, captioning, planning, or commercial APIs; only deterministic resampling, channel conversion, normalization, and format conversion are permitted post-generation. Open-source training and post-training datasets (e.g., paired speech and audio editing corpora~\cite{wang2023audit,cosyedit,niu2026voxcanvas}) are permitted provided all external resources are declared. Tasks span all seven modality combinations within the MMAE \emph{single} complexity category.

\subsection{Track 2: Agent Track}
\label{ssec:track2}

Participants build an \emph{autonomous audio editing agent} capable of planning, invoking open-source models and digital signal processing (DSP) tools (e.g., ASR, captioning, source separation, acoustic analysis, and generative editors), inspecting intermediate audio, and iteratively refining outputs without human-in-the-loop intervention. Track~2 covers all modalities and all six MMAE complexity categories: \emph{single, multi-part, multi-instruction, multi-audio, multi-round}, and \emph{multi-hop}. Every model component must have publicly released weights prior to November~1, 2026; open-weight LLMs may be served locally or via cloud APIs, whereas all audio and DSP models must run locally in a common computing environment.

\section{Benchmark, Evaluation and Baselines}
\label{sec:eval}
\textbf{Datasets: } During development, participants use the public MMAE benchmark\footnote{\url{https://huggingface.co/datasets/BoJack/MMAE}}~\cite{ma2026mmae}, comprising 2,000 examples and 17,741 atomic rubrics, each specifying a binary criterion for edit execution or content preservation. For final blind evaluation, we constructed two unseen test sets curated and manually verified through the same MMAE pipeline: 500 \emph{single}-complexity examples for Track~1 and 500 multi-complexity examples for Track~2. Test audio and instructions were provided for inference, while evaluation rubrics remained private during the competition and will be publicly released post-challenge.\\
\textbf{Metrics: }Teams submit edited waveforms with a JSONL manifest via the official submission SDK. Following MMAE~\cite{ma2026mmae}, each binary rubric $r \in \mathcal{R}_i$ on sample $i$ is scored ($s_{ir}\in\{0,1\}$) three times by a frozen \textbf{Qwen3-Omni-30B-A3B-Instruct} judge~\cite{qwen3omni} with shuffled choices and majority voting. We report \textbf{Instruction Following Rate (IFR)} over edit-execution rubrics, \textbf{Consistency Rate (CR)} over content/quality-preservation rubrics, and strict sample-level \textbf{Exact Match Rate (EMR)}:
\begin{equation}
\mathrm{EMR}=\frac{1}{N}\sum_{i=1}^{N}\mathbf{1}\!\left(\bigcap_{r\in\mathcal{R}_i} s_{ir}=1\right).
\vspace{-2pt}
\end{equation}
To further reduce stochastic variance in LLM-as-a-judge scoring, the full evaluation is repeated across three independent runs, and the averaged IFR, CR, and EMR are reported. Tracks are ranked independently by Overall EMR.\\
\textbf{Track 1 Baseline:} Open-source AuK base~\cite{auk2026} edits audio as instructed with Prompt Enhancer off, preserving input duration. On 1,003 public MMAE \emph{single} items, it achieves 42.12\% IFR, 75.78\% CR, and 7.58\% EMR.\\
\textbf{Track 2 Baseline:} Uses DeepSeek-V4-Flash as an LLM router orchestrating local DSP tools (speed, volume, and pitch adjustment), SAM-Audio-Large~\cite{samaudio} for source separation, and AuK~\cite{auk2026} (with Prompt Enhancer enabled) for generative editing, attaining 44.06\% IFR, 74.63\% CR, and 7.45\% EMR on the \textit{full} public MMAE set.

\section{Challenge Results}
\label{sec:results}

Running from September~1 to November~28, 2026 across registration, development, and blind evaluation phases, the challenge received 151 registration entries corresponding to 134 unique teams across 17 countries and regions, of which 59 unique teams completed final confirmation (37 opting into Track~1, 45 into Track~2, and 23 into both). In the blind evaluation phase, 15 teams in Track~1 and 31 teams in Track~2 produced valid leaderboard submissions. Top-ranked finalists undergo auditing for open-source weight compliance, inference reproducibility, and agent execution traces. Table~\ref{tab:results} reports the blind-test results of the top three entries and official baselines in each track.\\
\textbf{Key Findings.}
In both tracks, different systems achieved the highest IFR and CR. The top-ranked system in Track 1 achieved the highest CR, whereas its counterpart in Track 2 achieved the highest IFR. These results highlight the importance of jointly evaluating instruction following and consistency.

In Track~1, top systems adapt pretrained AuK~\cite{auk2026} using large-scale data curation, reinforcement learning (RL), and knowledge distillation.
The winner uses two-stage full fine-tuning with checkpoint merging on 11M filtered general and speech pairs and 200k refinement examples for previously uncovered tasks. The second-place system combines low-rank adaptation (LoRA), DiffusionART~\cite{wan2026diffusionartefficientstablescalable} RL with Qwen3-Omni~\cite{qwen3omni} rewards, and multi-seed selection. Supervised fine-tuning (SFT) mainly improves consistency, while RL improves instruction following.
The third-place system fine-tunes on 60k rule-based pairs with edit-region weighted loss. It then applies knowledge distillation from four edit-guided teacher checkpoints into a single student to match guided generation with conditional sampling without additional guidance.

In Track~2, all top systems perform inference-time planning and tool orchestration with reasoning LLMs~\cite{kimik3,deepseekv41flash,mimov26}, generative audio models~\cite{samaudio,dotsttsedit,acestep_1p5,auk2026}, and DSP tools. The first-place system employs multiple planning agents to generate diverse editing programs from structured tool specifications. The resulting programs are validated and iteratively refined based on execution feedback and audio assessments, with the final output selected from a cumulative candidate pool. The second-place system pairs DeepSeek-V4.1-Flash with a unified interface to 17 editing tools, task-specific guidelines, and crossfading at edit boundaries. It ranks multiple runs via zero-temperature Qwen3-Omni~\cite{qwen3omni} scoring. The third-place system employs a three-stage actor–critic cascade driven by Kimi K3, with up to 117 audio processing tools. It leverages dynamically generated task-specific rubrics, multi-model assessment, and acoustic analysis to guide iterative refinement and final candidate selection.

Overall, Track~2 agents reach higher accuracy (31.40\% vs.\ 21.67\% EMR; CR above 90.8\%) and naturally handle multi-audio, multi-round, and variable-duration edits, while Track~1 models offer fast single-pass inference at much lower compute cost.
\begin{table}[t]
\centering
\caption{Blind-test leaderboard results (\%) on the 500-item held-out test sets across both tracks, ranked by Overall EMR.}
\label{tab:results}
\vspace{2pt}
\setlength{\tabcolsep}{4.2pt}
\begin{tabular}{ccccccc}
\toprule
 & \multicolumn{3}{c}{\textbf{Single Model Track}} & \multicolumn{3}{c}{\textbf{Agent Track}} \\
\cmidrule(lr){2-4} \cmidrule(lr){5-7}
\textbf{Rank} & \textbf{IFR} & \textbf{CR} & \textbf{EMR} & \textbf{IFR} & \textbf{CR} & \textbf{EMR} \\
\midrule
1 & 62.96 & \textbf{88.09} & \textbf{21.67} & \textbf{73.25} & 91.67 & \textbf{31.40} \\
2 & \textbf{63.15} & 86.48 & 21.13 & 69.78 & \textbf{92.30} & 30.00 \\
3 & 59.85 & 79.42 & 19.13 & 68.83 & 90.84 & 26.73 \\
\midrule
Baseline & 40.07 & 73.99 & 7.00 & 42.18 & 76.24 & 8.60 \\
\bottomrule
\end{tabular}
\vspace{-4pt}
\end{table}

\section{Conclusion}
\label{sec:conclusion}
The ICASSP 2027 Audio Editing Challenge received valid submissions from 15 teams in the Single Model Track and 31 teams in the Agent Track. The results highlight the importance of large-scale data curation and post-training for single-model editing, as well as multi-agent planning, tool orchestration, and iterative refinement for agent-based editing. This inaugural challenge provides a foundation for future research on reliable, general-purpose audio editing across speech, music, and environmental sounds.

\clearpage

\bibliographystyle{IEEEtran}
\bibliography{refs}


\end{document}